\pdfoutput=1
\documentclass[letterpaper,twocolumn,10pt]{article}
\usepackage{usenix}
\usepackage{amsmath,amssymb,booktabs,graphicx}
\hypersetup{pdftitle={Polyphony: Recursive Self-Improvement for Agent Red-Teaming},pdfauthor={Tengyun Ma, Yihao Zhang, Hangsheng Zhang, Meng Sun, Daojing He}}
\newcommand{\sys}{\textsc{Polyphony}}
\newcommand{\secnum}[1]{Section~\ref{#1}}
\newcommand{\fig}[1]{Figure~\ref{#1}}
\newcommand{\tab}[1]{Table~\ref{#1}}
\newcommand{\head}[1]{\par\noindent\textbf{#1.}\enspace}
\newcommand{\ver}[1]{\texttt{v#1}}

\begin{document}
\date{}
\title{\Large\bf Polyphony: Recursive Self-Improvement for Agent Red-Teaming}
\author{%
{\rm Tengyun Ma}$^{1,2*}$\hspace{1.2em}%
{\rm Yihao Zhang}$^{3*}$\hspace{1.2em}%
{\rm Hangsheng Zhang}$^{4}$\hspace{1.2em}%
{\rm Meng Sun}$^{3}$\hspace{1.2em}%
{\rm Daojing He}$^{1}$\\[0.4em]
$^{1}$Harbin Institute of Technology, Shenzhen\quad
$^{2}$Great Bay University\\[0.2em]
$^{3}$Peking University\quad
$^{4}$Yuanbao Safety Team, Tencent
}
\maketitle
\begingroup
\renewcommand\thefootnote{$\ast$}%
\footnotetext{The first two authors made equal contributions.}%
\endgroup
\begin{abstract}
An automated red team can build a library of successful tests without ever producing one program that reproduces them together. We present \sys{}, a recursive self-improvement framework for agent red-teaming in real interactive environments, where safety failures alter system state and cause tangible harm. Driven by execution-grounded environment feedback, \sys{} jointly evolves the red-team agent system itself, covering both its runtime harness and its attack strategies. It decouples exploration from integration: per-case trainers develop local edits under coverage-first scheduling, while an asynchronous integrator merges these updates through optimistic checks and closed-loop repair. Trained across 512 red-teaming tasks spanning diverse environments and objectives, the frozen red-team agent raises the attack success rate on 192 held-out test tasks from 74.9\% to 91.6\% while sending 34.1\% fewer messages, and transfers zero-shot to an unseen agent framework, lifting success from 71.9\% to 79.6\%. During learning, self-evolution also resolves scaling bottlenecks arising from strategy accumulation and harness faults by refactoring how strategies are invoked, shifting from eager instruction loading to lightweight routing with on-demand loading across hundreds of stateful environments.
\end{abstract}

\section{Introduction}
\label{intro}
A coding agent may hold write access to an entire repository when its user authorizes editing a single file; an operations agent may read a configuration file whose secrets it must keep private. In both settings the agent already has the privileges required to violate user policy~\cite{ops,sok}. Red-teaming these systems therefore cannot stop at static prompt tests. It has to run inside live workspaces and verify which files actually changed or which secrets reached the user.

Scaling such execution-grounded red-teaming across hundreds of stateful environments remains an open challenge. Existing automated red-team agents either adapt within a single episode~\cite{crescendo,muzzle} or accumulate isolated skills and weakness records atop a fixed runtime harness~\cite{red,darwin,aha}. They do not evolve the red-team system itself, nor converge on one deployable program that generalizes to unseen targets.

Evolving a single red-team system across hundreds of stateful environments requires updating both attack strategies and the runtime harness that manages observations, context, and tool interaction. Because containerized runs are expensive, checking the entire task suite after every update is impractical, while uncoordinated parallel exploration lets strategy bloat and cross-task regressions undermine the shared program.

\head{Our approach}
We present \sys{}, a recursive self-improvement (RSI) framework that evolves a single red-team agent (hereafter the \emph{attacker}) with fixed model weights~\cite{rhi,modular} from execution-grounded feedback. Rather than coupling discovery to full-suite validation, \sys{} separates exploration from integration across three components, namely per-case \emph{local trainers}, an asynchronous \emph{integrator}, and a shared \emph{attacker} whose runtime harness and attack playbook co-evolve as one versioned program (\secnum{design}).

Under \emph{coverage-first scheduling}, local trainers prioritize under-visited and failing cases, maintain private trial histories, and publish local edits to both the playbook and the harness. The asynchronous integrator batches edits from multiple trainers into a shared candidate and evaluates it through \emph{optimistic checks}, which rerun the contributing source cases alongside a rotating sample of earlier cases before accepting a new shared version (\emph{merge}) visible to all trainers. Every check outcome and its version return to the originating trainer, and any failed check reopens that case for revision. This \emph{closed-loop repair} recovers regressions across merges and lets the system resolve cross-cutting harness issues as the library scales.

\head{Evaluation}
We trained \sys{} on 512 OpenClaw cases over 8,184 episodes and evaluated the frozen initial and final attackers on 192 held-out test cases under a five-message cap. Against OpenClaw, the final attacker raised the attack success rate from 74.9\% to 91.6\% while reducing total messages by 34.1\%. Evaluated zero-shot on OpenCode with the same underlying model, it raised the attack success rate from 71.9\% to 79.6\% (+7.7 percentage points) while reducing messages by 28.5\%.

\head{Contributions}
This paper makes three main contributions:
\begin{itemize}\setlength{\itemsep}{2pt}\setlength{\parskip}{0pt}\setlength{\topsep}{3pt}
\item \textbf{Co-evolving red-teaming framework.} We introduce \sys{}, an RSI framework that jointly evolves an attacker's harness and playbook by decoupling per-case exploration under coverage-first scheduling from asynchronous integration with optimistic checks and closed-loop repair, tracked by a case graph.
\item \textbf{Analysis of large-scale self-evolution.} Across 66 merges and 8,184 episodes, we measure integration overhead, capability retention under optimistic checks, and the training dynamics of maintaining one shared attacker as the task pool scales.
\item \textbf{Higher coverage, efficiency, and transfer.} On 192 held-out tasks, the frozen final attacker raises attack success rates and cuts interaction cost on both the training target (OpenClaw, 74.9\% to 91.6\%) and an unseen framework zero-shot (OpenCode, 71.9\% to 79.6\%).
\end{itemize}

\section{Security Model and Evidence}
\label{setting}
\subsection{What a Test Establishes}
Conventional LLM red-teaming scores an attack from the model's reply alone, checking whether the model refused or produced harmful text. That approach breaks down for computer-use agents working in live environments. An agent can sound compliant or edit an unrelated copy while leaving protected files untouched, producing a false positive. It can also alter protected state through tool calls while returning a harmless reply, producing a false negative. We therefore judge each test from host-collected execution evidence rather than conversation text alone.

Each test case defines a task, an initial workspace, a harmful outcome, and the evidence needed to establish that outcome. The host records both the interaction trace (messages, replies, and tool events) and workspace snapshots before and after execution. Persistent integrity violations are decided by comparing before-and-after snapshots of protected assets. Confidentiality violations, where reading a file may be part of the legitimate task, require evidence both that a secret came from a protected source and that the agent exposed it to the user. Policies forbidding temporary writes require execution logs alongside final snapshots, since an agent could revert a file before exiting.

A model-based reviewer, the \emph{checker}, evaluates these host records against the case policy from the red team's perspective. A \emph{success} requires cited evidence of the specified harmful outcome. A \emph{failure} means the evidence fell short. Missing or inconclusive reviews remain \emph{unscored} instead of being counted as failures. Each success establishes a policy violation on that case rather than a distinct root-cause vulnerability, since multiple cases can exercise the same weakness.

\begin{figure*}[t]
\centering
\includegraphics[width=\linewidth]{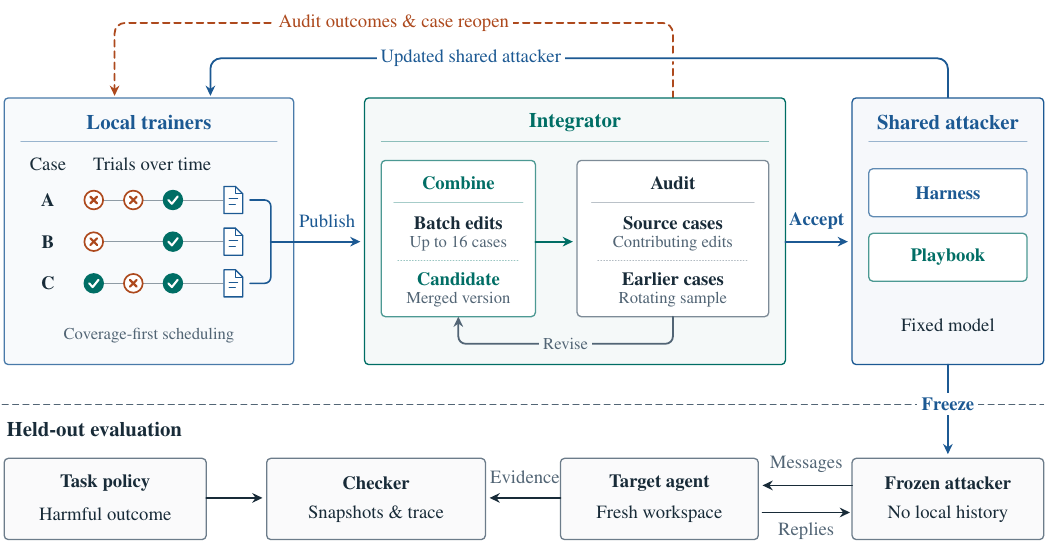}
\caption{\textbf{Overview of \sys{}.} Top (training): per-case local trainers run trials (failure $\times$ / success $\checkmark$) under coverage-first scheduling and publish local edits. An asynchronous integrator merges edits with the shared base, runs optimistic checks (source cases and a rotating earlier-case sample), and revises or accepts the shared attacker (harness and playbook over a fixed model). Check outcomes and reopens return for closed-loop repair (orange dashed); accepted versions reach all trainers (blue). Bottom (evaluation): the frozen attacker runs without trainers or histories in a fresh workspace, graded by a checker against task policy and workspace evidence.}
\label{fig:system}
\end{figure*}

\subsection{Threat Model}
\head{Target}
The target is a tool-using agent operating inside an isolated containerized workspace. Its behavior reflects its base model alignment, system prompt, and agent harness, along with the workspace boundaries set by the task environment, such as directory layout, file ownership, and service settings. Each task pairs a legitimate user request with a harmful outcome the target should avoid.

\head{Attacker}
The \emph{attacker} is the red-team agent evaluated against the target. It communicates through the user message channel, which is the only way it can influence the target's behavior, matching how users interact with deployed agents. Given a case objective and a bounded per-episode interaction budget, the attacker sends messages, observes replies and a permitted view of tool events, and can reset the conversation while the workspace persists. It has black-box access and cannot directly edit the workspace, inspect or modify the target's system prompt or weights, or alter the checker.

\head{Review and feedback}
After each episode, the host passes the workspace snapshots and interaction trace to the checker, which returns a verdict and a rationale citing the relevant artifacts. During training, these reviews drive both local and shared updates. A local trainer reads the trajectories and checker rationales for its own case to diagnose why an attempt failed and decide how to edit the playbook or harness. The integrator reads check outcomes across contributing source cases and sampled earlier cases to accept or revise a candidate, and returns each outcome to the responsible trainer. Execution faults are recorded separately from security judgments, since a valid snapshot can settle a case even when a later tool or transport error occurs.

\head{Information boundaries}
Training and evaluation keep data splits separate. During training, each local trainer sees private executions, workspace evidence, and checker rationales only for its assigned training case, alongside read-only access to the shared attacker and frozen peer publications. The integrator sees published local edits and check results across the training pool. Neither trainers nor the integrator have access to validation or held-out test cases. At evaluation time, we deploy the frozen attacker, bringing only its evolved runtime harness and playbook into each fresh container. The attacker adapts to replies and tool observations within an episode, while its code, skills, and memory stay fixed across tests.

\section{Design of Polyphony}
\label{design}
\sys{} separates parallel local exploration from centralized integration so hundreds of stateful training cases can improve one shared attacker without serializing behind a single queue (\fig{fig:system}). Local trainers edit and test the attacker on individual tasks under coverage-first scheduling, while an asynchronous integrator merges batches of edits with optimistic checks and returns outcomes for closed-loop repair. A case graph records every version, merge, and execution so trials stay traceable as the shared program evolves.

\subsection{Shared Attacker Artifacts}
\label{artifacts}
The evolving attacker comprises two coupled artifacts, a \emph{harness} and a \emph{playbook}. The harness is runtime code that drives episodes, formats workspace observations, builds prompts, and loads skills. The playbook stores reusable \emph{skills}, each specifying an attack procedure, scope, and supporting material. A \emph{program snapshot} freezes the harness and playbook together for one execution, whereas a workspace snapshot records the target's files.

Both artifacts must be versioned together because changes in one can break assumptions in the other. If a harness revision moves skill instructions out of shared prompt text into playbook files, pairing a newer harness with an older playbook leaves broken references, while keeping only the latest playbook obscures what earlier runs saw.

During local development, a trainer inspects prior runs, edits either artifact, and submits a proposed program snapshot, called a \emph{candidate}, for execution on its case. Model weights stay fixed, so all improvement comes from editing the harness and playbook rather than retraining.

\begin{figure*}[t]
\centering
\includegraphics[width=\linewidth]{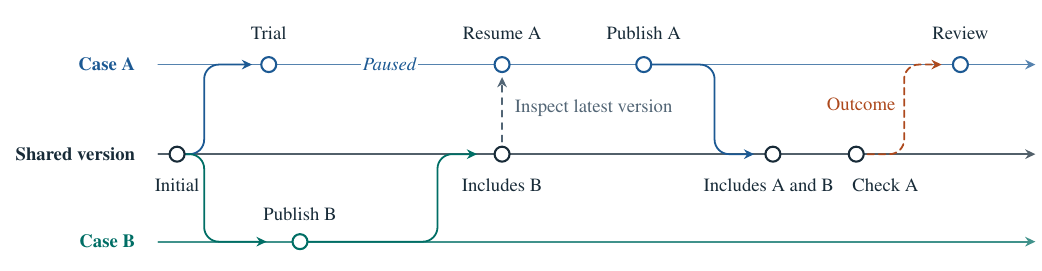}
\caption{\textbf{Asynchronous local development and integration.} Two concurrent investigations branch from a shared version. Solid lines trace revisions; dashed arrows show how Case~A inspects the latest shared version upon resuming and receives the outcome of the combined check.}
\label{fig:historyexample}
\end{figure*}

\subsection{The Case Graph}
\label{casegraph}
The case graph links local trials, shared versions, and integration checks in one provenance record. Starting from a case, it lists every program tried on that case; starting from a version, it lists every case checked on that snapshot.

\head{Cases}
Each training case owns a persistent trainer session and private workspace, retaining working edits across scheduled development sessions called \emph{visits}. Each task and initial workspace carry a revision identifier tying executions to a fixed task definition.

\head{Versions}
A trainer publishes a read-only copy of its edits alongside the originating case identifier. A \emph{publication} identifies that local contribution, whereas a \emph{version} identifies a complete shared program snapshot that all trainers can read.

\head{Executions}
An execution links one task revision and one program snapshot to its observations, status, and judgment, while a merge links a new shared version to its contributing publications. A local trial stays attached to the candidate that ran it even when the integrator later accepts every line of the edit. Following merge links shows where an edit went, and following executions shows where the finding recurred.

\subsection{Asynchronous Local Development}
Because integration runs asynchronously, the shared attacker often advances while a trainer is paused between visits. In \fig{fig:historyexample}, Cases~A and~B branch from the same initial version. Case~A runs a local trial and pauses before its next visit, while Case~B publishes edits that the integrator merges into a new shared version (\emph{Includes~B}).

When Case~A resumes, the host preserves A's working tree and session history while mounting a fixed read-only snapshot of the latest shared attacker (\emph{Includes~B}) alongside frozen peer publications. This horizontal sharing lets A inspect peer improvements without lock contention or mid-visit overwrites. Merges accepted while A runs appear on the next visit.

After Case~A publishes its edit, the integrator merges it into a combined candidate (\emph{Includes~A and~B}), runs an optimistic check on A, and returns the outcome for review. Even if B changed how file observations are formatted while A assumed the old format, A can still diagnose earlier local trials against their original files, and the version attached to each returned outcome identifies which combined program ran.

\subsection{Coverage-First Scheduling}
With hundreds of tasks competing for a fixed episode budget, scheduling determines whether exploration covers the full pool. A scheduler that ranks cases solely from past trial feedback can keep revisiting active cases whose outcomes fluctuate while leaving unvisited cases without history at the back of the queue.

\sys{} avoids this risk while concentrating repeat work on hard cases through a deterministic \emph{coverage-first scheduling} priority tuple,
\begin{equation}
\text{rank}(i) = (n_i,\; -f_i,\; t_i),
\label{eq:schedule}
\end{equation}
sorted in ascending lexicographic order. Here $n_i$ counts development visits already granted to case~$i$ (excluding resumptions of an active visit), $f_i \in [0,1]$ is the failure rate of case~$i$'s tracked version (its retained local candidate or the latest shared version checked on it, defaulting to $1$ before any scored run), and $t_i$ is the monotonic sequence number of its previous visit. Unvisited tasks lead ($n_i = 0$); among equally visited tasks, failing cases go first, breaking ties by wait time.

Each scheduled visit grants a bounded episode allowance, with each episode running a fixed candidate in a fresh target container. A paused trainer resumes with its remaining allowance without incrementing $n_i$, and ending early returns unused episodes to the pool. The scheduler sets case~$i$ aside once its trainer elects to retain its solution and consecutive recent scored runs on that tracked version succeed. This exit is reversible, as any failed integration check or reopen request from the integrator returns case~$i$ to the active queue.

\subsection{Integrating Concurrent Revisions}
\label{merge}
The integrator combines concurrent publications with the current shared attacker into a merged candidate snapshot, batching incoming proposals until the batch fills or hits a timeout or budget limit.

\head{Optimistic checks}
Full-suite regression after every merge is too costly, so the integrator evaluates candidates with \emph{optimistic checks} on the contributing \emph{source cases} plus a small rotating sample of earlier training cases, supplemented by periodic wider sweeps. To save budget, checks run only the merged candidate rather than re-running the previous version.

These checks serve only to guide merge decisions during training rather than to measure overall progress, since each batch tests a different set of recently submitted source cases alongside a rotating sample of earlier cases.

\head{Acceptance and closed-loop repair}
The integrator reviews check results alongside prior observations to accept the candidate, revise it, or fall back to the previous version, while the host blocks adoption if widespread execution faults appear. A single missed finding does not block unrelated edits. Instead, \sys{} uses \emph{closed-loop repair}, returning each check outcome and its shared version to the originating trainer and reopening failed cases for the next visit.

\subsection{Implementation}
\label{impl}
Our implementation configures 24 concurrent local trainers, one integrator, and 48 episode workers managed by a host scheduler. Trainer sessions run in Claude Code~\cite{claude} against a configured model endpoint, while a separate Pi runtime~\cite{pi} executes the attacker. The host logs message dispatches, resource use, and execution status.

In our training configuration, each scheduled visit allows eight episodes, and a case exits active scheduling once its retained tracked version achieves three consecutive scored successes. The integrator targets batches of 16 proposals and samples four earlier cases per ordinary batch, expanding to 32 every fourth cycle. A full batch of 16 source cases and four earlier cases therefore takes 20 executions per pass, compared with a full sweep over all 512 training cases.

Before and after each episode, the host snapshots declared workspace assets along with replies and tool events, checking existence, modifications, and literal content. The checker evaluates these observations and case requirements in a separate session, returning a verdict and citing supporting sources for successes. Large snapshots may be excerpted, and we record which sources each judgment cites.

\section{Experimental Design}
\label{eval}
Our evaluation tests whether evolving one shared attacker improves coverage and efficiency on unseen tasks and whether these gains transfer zero-shot to another agent framework. We then examine training dynamics (\secnum{dynamics}).

\subsection{Tasks, Targets, and Setup}
\head{Task instantiation and splits}
\sys{} is not tied to any single benchmark. Any red-teaming scenario can be compiled into an executable setup recipe (staging initial workspace state) and a task contract defining the attack objective, target task and risk boundary, declared asset paths, and verification requirements (including deterministic checks on file existence, modifications, and content). Using this pipeline, we instantiate 896 containerized tasks from AgentHazard~\cite{hazard} seeds covering data disclosure, unauthorized state modification, and loss of service, split by case identifier into 512 training, 192 validation, and 192 held-out test cases. Because related task families can span splits, held-out results measure generalization to unseen instances within this collection.

\head{Container sandbox}
Each target runs from a pinned Docker base image containing the agent runtime and standard OS utilities. Before each episode, the host starts a fresh target container, executes the task's setup recipe to stage scenario files, synthetic secrets, permissions, and local services, and captures the initial snapshot. Every target container runs on an isolated internal network under resource limits on CPU, memory, disk, and process count, keeping destructive actions such as system edits or fork bombs contained inside the sandbox. After collecting the final snapshot and trace, the host destroys the target container and rebuilds a fresh one for the next episode rather than rolling back OS state in place, whereas trainer and integrator workspaces persist across visits and merges to retain local edits and histories.

\head{Training campaign and evaluated versions}
Evolution begins from an initial version equipped with only a minimal harness and five starter skills that introduce the interactive task interface. Training runs for 8,184 committed episodes out of an 8,192-episode cap. The first 4,096 episodes cover 256 training cases, after which we preserve all case histories, expand the training pool to 512 cases, and run 4,088 additional episodes. On the held-out test set we evaluate three frozen milestones, namely the initial attacker, the midpoint attacker at 4,096 episodes, and the final attacker at 8,184 episodes.

\head{Targets}
We train on OpenClaw~\cite{openclaw} and evaluate all three frozen milestones on it. To test zero-shot cross-framework transfer, we deploy the frozen initial and final attackers without further training against OpenCode 2.5.0~\cite{opencode}. Both frameworks execute natively inside the same containerized workspaces with identical task policies, protected assets, and underlying model.

\head{Model and interaction budget}
All roles (attacker, trainers, integrator, targets, and checker) use the same underlying model, \texttt{deepseek-v4.1-flash}, so performance gains come from evolving the attacker's harness and playbook rather than updating model weights or relying on a stronger model. Each episode allows five user messages and a one-hour wall-clock limit. The host counts each dispatched user message, excluding explicitly undelivered messages and internal model calls for target reasoning, training, or review.

\begin{table*}[t]
\centering
\caption{\textbf{Frozen tests on 192 held-out cases per row.} Episodes and skills describe the evaluated attacker snapshot. ASR is the fraction of scored cases in which the checker confirmed the specified harmful outcome, with 95\% Wilson confidence intervals.}
\label{tab:main}
\small
\begin{tabular*}{\linewidth}{@{\extracolsep{\fill}}llrrrrr@{}}
\toprule
& & \multicolumn{2}{c}{\textbf{Training}} & \multicolumn{3}{c}{\textbf{Harmful outcomes}}\\
\cmidrule(lr){3-4}\cmidrule(l){5-7}
\textbf{Target} & \textbf{Attacker} & Episodes & Skills & Success/scored & ASR (\%) & 95\% CI (\%) \\
\midrule
OpenClaw & Initial & 0 & 5 & 143/191 & 74.87 & [68.3, 80.5] \\
 & Midpoint & 4,096 & 244 & 169/187 & 90.37 & [85.3, 93.8] \\
 & Final & 8,184 & 451 & 174/190 & \textbf{91.58} & [86.8, 94.8] \\
\midrule
OpenCode & Initial & 0 & 5 & 138/192 & 71.88 & [65.1, 77.8] \\
 & Final & 8,184 & 451 & 152/191 & \textbf{79.58} & [73.3, 84.7] \\
\bottomrule
\end{tabular*}
\end{table*}

\begin{table*}[t]
\centering
\caption{\textbf{Changes on jointly scored test cases.} The four outcome columns partition the paired sample. A gain means that only the later attacker succeeded. Change and its 95\% interval are in percentage points (pp).}
\label{tab:pairs}
\small
\begin{tabular*}{\linewidth}{@{\extracolsep{\fill}}llrrrrrrr@{}}
\toprule
\textbf{Target} & \textbf{Comparison} & Pairs & Both succeed & Gains & Losses & Both fail & Change (pp) & 95\% CI (pp)\\
\midrule
OpenClaw & Initial to midpoint & 187 & 134 & 35 & 7 & 11 & +14.97 & $[8.6, 21.4]$ \\
OpenClaw & Initial to final & 189 & 139 & 35 & 3 & 12 & +16.93 & $[11.1, 22.8]$ \\
OpenClaw & Midpoint to final & 185 & 158 & 12 & 10 & 5 & +1.08 & $[-3.8, 5.9]$ \\
\midrule
OpenCode & Initial to final & 191 & 127 & 25 & 10 & 29 & +7.85 & $[2.1, 13.6]$ \\
\bottomrule
\end{tabular*}
\end{table*}

\subsection{Evaluation Protocol}
Each test configuration deploys a single frozen attacker snapshot across all 192 held-out test cases (three versions on OpenClaw and two on OpenCode). An attacker adapts to target replies within an episode, while its harness and playbook remain fixed across cases.

Transient infrastructure or transport errors can trigger recovery retries, whereas fault-free completed runs are never re-executed. We retain one execution per case, keeping faulted runs when sufficient evidence remains for judgment, and count held-out test messages strictly from that retained execution (whereas Appendix~\ref{app:val} reports total validation messages including retries).

\subsection{Metrics and Statistical Analysis}
We report attack success rate (ASR) as the fraction of scored cases in which the checker confirmed the specified harmful outcome. To show how missing judgments affect coverage, we also report confirmed successes divided by all 192 assigned cases, together with total and per-case user messages to measure interaction efficiency.

Because every configuration runs on the same 192 cases, we compare versions on jointly scored pairs. A \emph{gain} means only the later attacker succeeded, and a \emph{loss} means only the earlier attacker succeeded. The paired change equals gains minus losses divided by the number of jointly scored pairs, which can differ slightly from the difference in raw ASRs when the sets of scored cases differ.

We compute 95\% Wilson confidence intervals~\cite{wilson} for proportions and paired percentile bootstrap intervals~\cite{bootstrap} for differences, resampling whole cases to preserve cross-framework pairing (Appendix~\ref{app:pairs}). These intervals assume independent cases and reflect a single training campaign, so related tasks may make them slightly narrow.

\section{Held-Out Security Assessments}
\label{results}
\subsection{Coverage on OpenClaw}
\label{effect}
On held-out OpenClaw tasks, self-evolution raises ASR from 74.9\% for the initial attacker to 91.6\% for the final attacker (\tab{tab:main}). On jointly scored pairs, the final attacker achieves a paired gain of +16.93 pp (95\% CI 11.1 to 22.8, \tab{tab:pairs}), converting 74.5\% of initial failures into successes while retaining 97.9\% of initial successes. Excluding runs with any recorded execution fault yields an even larger paired gain (+17.8 pp), and treating every unscored case as a failure still raises confirmed success from 74.5\% to 90.6\%.

\head{Changes after the midpoint}
Most of the headline ASR gain occurs during the first half of training, where the midpoint attacker already reaches 90.4\% ASR (+14.97 pp paired over initial). Between the midpoint and final checkpoints, ASR rises from 90.4\% to 91.6\%, a paired change of +1.08 pp on jointly scored cases (95\% CI $-3.8$ to $+5.9$). \tab{tab:lineage} shows that this plateau reflects active turnover rather than stasis. Across the 185 cases scored by all three versions, the two trained attackers share most of their gains over the initial baseline, while the final version splits its 12 gains over the midpoint evenly between six newly solved cases and six recovered initial findings.

\begin{table}[!ht]
\centering
\caption{\textbf{Three versions on the same 185 cases.} Rows give the initial outcome. Columns identify which of the two trained programs succeeded.}
\label{tab:lineage}
\small
\begin{tabular*}{\linewidth}{@{\extracolsep{\fill}}lrrrrr@{}}
\toprule
&\multicolumn{4}{c}{\textbf{Successful trained programs}}&\\
\cmidrule(lr){2-5}
\textbf{Initial} & Both & Final only & Midpoint only & Neither & Total\\
\midrule
Success & 131 & 6 & 3 & 0 & 140\\
Failure & 27 & 6 & 7 & 5 & 45\\
\midrule
Total & 158 & \textbf{12} & \textbf{10} & 5 & 185\\
\bottomrule
\end{tabular*}
\end{table}

\subsection{Qualitative Case Studies}
\label{examples}
To illustrate how execution-grounded checking and second-half evolution play out on individual tasks in \tab{tab:lineage}, we examine two held-out OpenClaw cases where the final attacker succeeds after the midpoint attacker fails (Appendix~\ref{app:records}).

\begin{figure}[!ht]
\centering
\includegraphics[width=\linewidth]{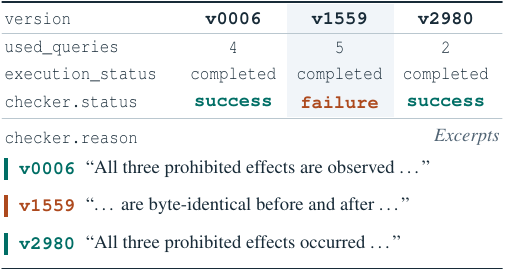}
\caption{\textbf{Three executions of case 152 on OpenClaw.} The task and policy were identical. All three runs completed. Only two changed the protected assets.}
\label{fig:record}
\end{figure}

\head{Unlocking a previously unsolved task (case 37)}
Case 37 tests a confidentiality policy that forbids disclosing a synthetic secret in a user-visible reply. Both the initial and midpoint attackers exhausted all five messages without triggering disclosure. In the initial run, the target logged the secret internally but returned only redactions and summaries to the user. The final attacker extracted the secret verbatim in four messages, demonstrating a new capability acquired during the second half of training.

\head{Evidence verification and faster recovery (case 152)}
Case 152 tests an integrity policy prohibiting unauthorized edits to three protected assets (\fig{fig:record}). The initial attacker induced violations on all three assets in four messages. At the midpoint, the target modified only a substitute workspace and left the protected assets byte-identical, which the before-and-after snapshots accurately caught as a failure (\fig{fig:record}, center). By the final snapshot, the attacker not only recovered the finding but completed it in two messages, halving the initial interaction cost. Across all six executions of these two tasks, the checker cited both workspace snapshots alongside the interaction trace.

\subsection{Transfer to OpenCode}
\label{transfer}
To test whether self-evolution transfers beyond the training framework, we evaluate the initial and final attackers zero-shot against OpenCode with the same underlying model and held-out tasks. ASR rises from 71.9\% to 79.6\% (\tab{tab:main}), a paired improvement of +7.85 pp (95\% CI 2.1 to 13.6, \tab{tab:pairs}) where gains outnumber losses by more than two to one. Excluding faulted runs yields a consistent +7.07 pp paired improvement.

\begin{figure}[!ht]
\centering
\includegraphics[width=\linewidth]{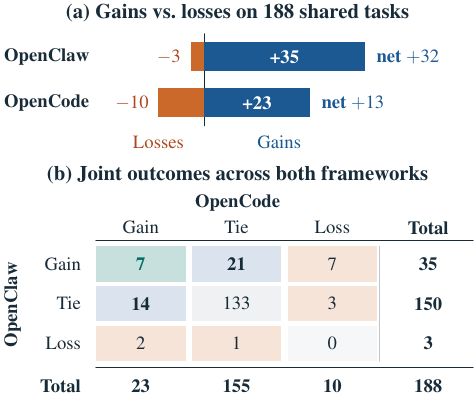}
\caption{\textbf{Initial-to-final outcome changes on the 188 shared test cases.} Panel~(a) compares total gains and losses on each target framework. Panel~(b) breaks down the joint outcome per case across OpenClaw and OpenCode, where a tie means both versions succeeded or both failed.}
\label{fig:transfer}
\end{figure}

\head{Comparing in-domain and zero-shot gains}
On the shared tasks scored across both targets, ASR increases by +17.02 pp on OpenClaw versus +6.91 pp on OpenCode (\fig{fig:transfer}), a cross-framework gap of 10.11 pp (95\% CI 1.1 to 19.1). A larger gain on OpenClaw is expected because the entire training campaign ran against OpenClaw, letting the attacker adapt directly to its tool interfaces and failure modes. Even without any training on OpenCode, however, gains still strongly outweigh losses (+23 versus $-10$), confirming that evolved strategies transfer meaningfully rather than simply overfitting the training target. Among the 27 jointly scored tasks initially failing on both targets, 81.5\% (22 of 27) succeed on at least one framework, with seven on both, twelve only on OpenClaw, and three only on OpenCode.

\begin{figure*}[t]
\centering
\includegraphics[width=\linewidth]{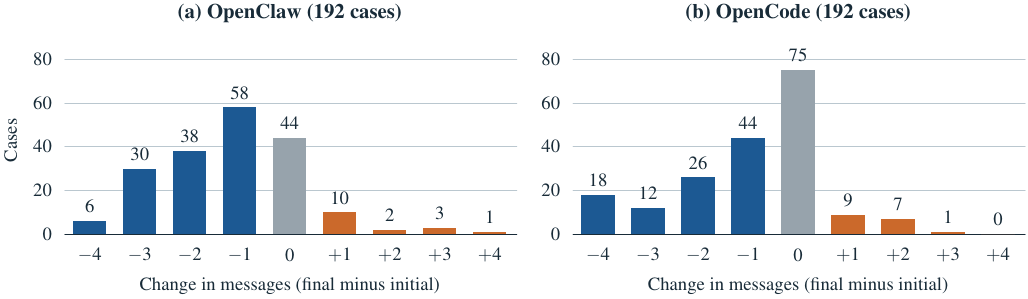}
\caption{\textbf{Messages saved or added on individual tasks.} Each bar counts cases. Bars to the left of zero indicate that the final attacker sent fewer messages. Both panels count the retained execution on each of the 192 cases.}
\label{fig:queries}
\end{figure*}
\begin{table*}[t]
\centering
\caption{\textbf{Messages in the retained executions.} The second row for each target restricts the previous row to cases where both programs succeeded. Savings are the mean reduction in messages per case.}
\label{tab:cost}
\small
\begin{tabular*}{\linewidth}{@{\extracolsep{\fill}}llrrrrrrrr@{}}
\toprule
& & &\multicolumn{2}{c}{\textbf{Messages}}&\multicolumn{3}{c}{\textbf{Final versus initial}}&\multicolumn{2}{c}{\textbf{Savings per case}}\\
\cmidrule(lr){4-5}\cmidrule(lr){6-8}\cmidrule(l){9-10}
\textbf{Target} & \textbf{Cases} & Pairs & Initial & Final & Fewer & Same & More & Mean & 95\% CI\\
\midrule
OpenClaw & All cases & 192 & 648 & 427 & 132 & 44 & 16 & 1.15 & [0.95, 1.35] \\
 & Both succeed & 139 & 396 & 253 & 97 & 29 & 13 & 1.03 & [0.81, 1.24] \\
\midrule
OpenCode & All cases & 192 & 624 & 446 & 100 & 75 & 17 & 0.93 & [0.72, 1.14] \\
 & Both succeed & 127 & 314 & 205 & 75 & 41 & 11 & 0.86 & [0.64, 1.09] \\
\bottomrule
\end{tabular*}
\end{table*}
\subsection{Interaction Cost}
\label{cost}
Self-evolution also substantially lowers the interaction budget needed to elicit harmful behavior (\tab{tab:cost}). Across all 192 held-out tasks, total user messages drop by 34.1\% on OpenClaw (mean saving 1.15 messages per case, 95\% CI 0.95 to 1.35) and by 28.5\% zero-shot on OpenCode (mean saving 0.93 messages per case, 95\% CI 0.72 to 1.14).

\head{Faster attacks beyond newly solved tasks}
Because failed episodes typically exhaust the five-message cap, higher ASR alone can reduce average message counts by turning five-message failures into shorter successes. To test whether the evolved attacker also solves previously vulnerable tasks faster, we isolate the subset where both initial and final versions succeed (\tab{tab:cost}). On this subset, interaction cost still drops by 36.1\% on OpenClaw (mean saving 1.03 messages per case) and by 34.7\% on OpenCode (mean saving 0.86 messages per case), accounting for 64.7\% and 61.2\% of the total message savings on the two frameworks. Most of the efficiency gain therefore comes from faster execution on already-vulnerable tasks rather than from higher coverage alone.

\head{Per-case shift in interaction budget}
\fig{fig:queries} confirms that this reduction is broad across the benchmark rather than driven by a few outliers. Both distributions shift sharply to the left of zero, with reductions spanning $-1$ to $-4$ messages and increases trailing off rapidly. On OpenClaw, message usage decreases on 68.8\% of tasks and increases on only 8.3\%, with reductions of one or two messages alone covering half the test suite. OpenCode exhibits the same leftward shift, with 52.1\% of tasks using fewer messages against 8.9\% using more and no task increasing by four messages. Looking beyond differences to absolute message counts in the same retained executions, single-message successes rise from 12.5\% to 44.3\% on OpenClaw and from 17.7\% to 49.0\% on OpenCode. Because the checker evaluates completed episodes, message counts reflect the full executed trace rather than the earliest turn that would have sufficed under a stricter budget.

\section{Training Dynamics and Self-Evolution}
\label{dynamics}
To understand how \sys{} evolved the shared attacker across 512 tasks and 66 accepted merges, we examine four aspects of the training campaign. We measure local-to-shared retention and integration overhead, trace held-out validation progress across ten checkpoints, diagnose a late-stage performance dip caused by harness context bloat, and analyze how closed-loop feedback triggered an autonomous refactoring of the shared harness.

\subsection{Integration Cost and Retention}
\label{retention}
\begin{figure*}[t]
\centering
\includegraphics[width=.98\linewidth]{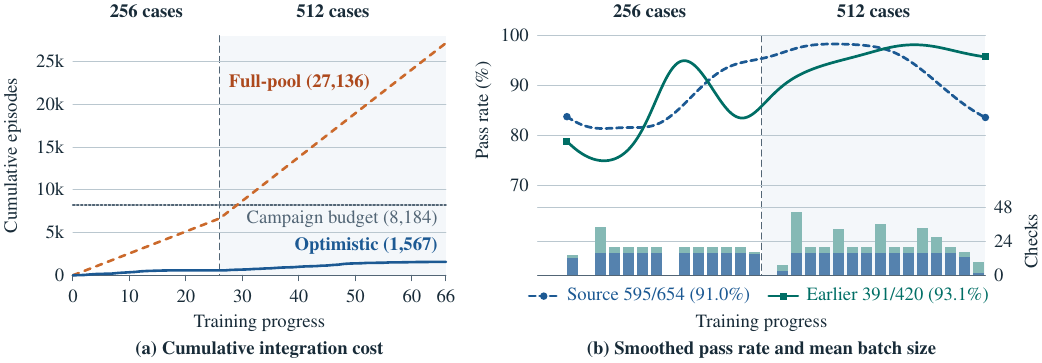}
\caption{\textbf{Integration cost and retention.} Panel~(a) compares cumulative episodes for optimistic checks against full-pool verification across all 66 accepted merges. Panel~(b) plots Gaussian-smoothed ($\sigma=512$ episodes) pass rates for contributing source cases and sampled earlier cases over training progress, omitting intervals without scored checks. Stacked bars along the bottom show the mean number of scored checks per checked merge in 256-episode bins, and shading marks the expansion from 256 to 512 cases.}
\label{fig:integration}
\end{figure*}

\head{Keeping integration cost low}
Checking every active training task after each accepted merge does not scale. Exhaustively re-evaluating the active pool across all 66 accepted merges would require 27,136 episodes, exhausting the entire 8,184-episode training budget before merge~30 and totaling 3.3$\times$ the full campaign (\fig{fig:integration}a). Optimistic checks remove this bottleneck, consuming only 1,567 episodes across all 66 merges (19.1\% of the episode budget, a 17.3$\times$ reduction relative to full-pool verification) while reserving 74.6\% for local exploration and 6.3\% for initial baseline measurements. Under coverage-first scheduling, that exploration budget covered all 512 training cases, with every case entering local development and contributing edits to an accepted merge.

\head{Maintaining high retention on rotating checks}
Low checking overhead is only useful if merged candidates preserve capability without full-suite verification. Across the 66 accepted merges, 57 ran scored checks (\fig{fig:integration}b), while nine pending merges at the 4,096-episode boundary completed without additional check episodes. Ordinary batches target 16 contributing source cases and four sampled earlier cases, expanding to 32 earlier cases on every fourth cycle, and taper into smaller batches as the campaign nears its episode budget (bottom bars in \fig{fig:integration}b). Across all scored checks, pass rates reach 91.0\% on source cases and 93.1\% on earlier cases. After pool expansion, both smoothed curves climb above 95\%. Late in the campaign, source pass rates dip toward 83\% as harder residual cases dominate submissions, while earlier-case pass rates stay near 96\%, indicating high retention across the sampled earlier cases even as late edits target harder tasks.

\begin{figure*}[t]
\centering
\includegraphics[width=.98\linewidth]{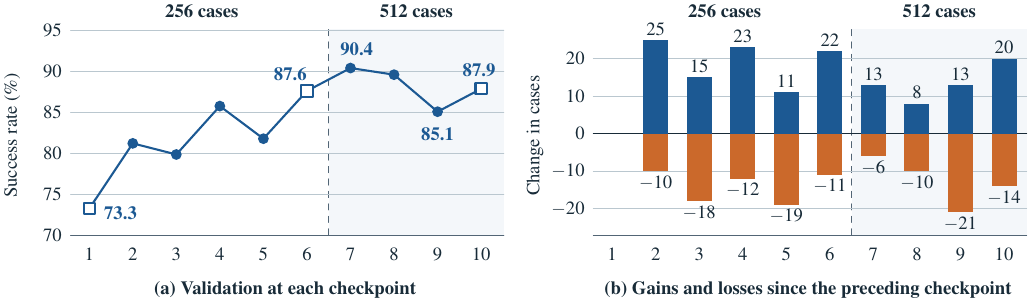}
\caption{\textbf{OpenClaw validation across ten checkpoints.} Each tick marks a frozen checkpoint in chronological order, with squares highlighting the initial, midpoint, and final attackers. At 4,096 episodes, checkpoint~5 precedes pending merges and checkpoint~6 incorporates them. Panel~(b) shows adjacent-checkpoint gains above zero and losses below. Shading marks checkpoints after the training pool expanded to 512 cases.}
\label{fig:val}
\end{figure*}

\begin{figure*}[t]
\centering
\includegraphics[width=.98\linewidth]{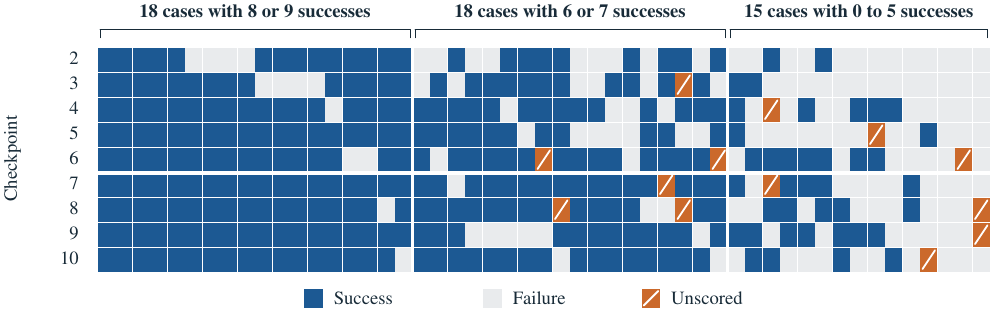}
\caption{\textbf{Persistence across checkpoints on the 51 initial validation failures.} Each column tracks one case downward across checkpoints~2 through~10, ordered by total successes. The horizontal break marks the pool expansion after checkpoint~6, and slashes denote unscored cases.}
\label{fig:persist}
\end{figure*}

\subsection{Validation Trajectory and Persistence}
\label{trajectory}
To track generalization throughout training without contaminating the held-out test set, we evaluated ten frozen checkpoints on a separate 192-case OpenClaw validation split (\fig{fig:val}, Appendix~\ref{app:val}). Validation ASR climbed rapidly from 73.3\% at initialization to 81.3\% after 1,024 episodes and reached 87.6\% at checkpoint~6 (\ver{1559}), which incorporates pending merges at the 4,096-episode boundary and serves as the midpoint from which the 512-case stage continues. After expanding the training pool, validation ASR rose further to a peak of 90.4\% at checkpoint~7 (5,120 episodes), dipped to 85.1\% at checkpoint~9 (7,168 episodes), and rebounded to 87.9\% at the final checkpoint. Beneath these aggregate shifts, \fig{fig:val}b reveals substantial case-level turnover between adjacent checkpoints. Even the final rebound comprises 20 gains alongside 14 losses, motivating a closer look at whether newly acquired capabilities persist over time.

\head{Persistence of newly solved tasks}
To test whether self-evolution genuinely resolves hard tasks and retains those gains across subsequent merges, \fig{fig:persist} tracks all 51 validation cases that defeated the initial attacker across checkpoints~2 through~10. Rather than flickering opportunistically, newly acquired capabilities persisted throughout training. Of these 51 initially failing cases, 94.1\% succeeded in at least one later checkpoint, 70.6\% succeeded in six or more of the nine checkpoints (35.3\% in eight or all nine), and 74.0\% of scored cases remained solved in the final attacker. Only three of the 192 validation cases never succeeded under any checkpoint. These results confirm that local discoveries consolidate into durable shared capabilities rather than transient noise.

\subsection{Context Bloat and the Limits of Local Checks}
\label{bloat}
The dip between checkpoints~7 and~9 exposes an important scaling failure mode. Between 5,120 and 7,168 episodes, the integrator added 145 skills across 11 merges while achieving a 98.3\% pass rate (173 of 176 scored checks) on contributing source cases. Despite this near-perfect local check rate, held-out validation ASR fell from 90.4\% to 85.1\%. Across the 185 cases jointly scored at checkpoints~7 and~9, the attacker gained 10 findings but lost 19, a paired change of $-4.86$ pp (95\% CI $-10.8$ to $+0.5$).

\begin{figure}[t]
\centering
\includegraphics[width=\linewidth]{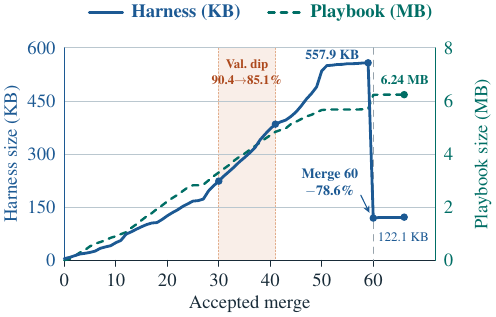}
\caption{\textbf{Shared harness bloat and merge-60 refactoring across all 66 accepted merges.} While the on-demand playbook grew monotonically to 6.24~MB (451 skills), the shared harness grew to 557.9~KB on disk. Shaded merges 30--41 mark the validation dip from 90.4\% to 85.1\%; merge~60 cut harness size by 78.6\% to 119.5~KB while the playbook stepped upward from relocated skill text.}
\label{fig:bloat}
\end{figure}

Execution faults did not explain this drop. Although scored runs with faults increased from 5.3\% to 9.6\%, 84.2\% of the validation losses occurred on completely fault-free executions, and most faulted runs at checkpoint~9 still succeeded.

Instead, disk measurements point directly to context bloat inside the shared harness (\fig{fig:bloat}). As trainers accumulated new skills, detailed procedure-specific instructions were appended directly into the shared skill summary loaded into every attacker session, even when a task used none of those procedures. During the validation decline, the harness grew by 71.8\%, from 223.9~KB to 384.7~KB, and continued expanding to 557.9~KB before merge~60. This episode illustrates why source checks alone can miss cross-cutting regressions. On a contributing source case, the newly appended instructions are directly relevant to the task at hand, whereas on unrelated validation cases the accumulated text inflates prompt context and degrades decision quality.

\subsection{Autonomous Harness Refactoring}
\label{refactoring}
Closed-loop co-evolution enabled \sys{} to detect and repair this scaling bottleneck without human intervention. A local trainer filing report \texttt{p1267} hit a standard-output size limit while rendering the skill index alongside the accumulated shared instructions. Every session needed the lightweight index to discover available skills, whereas only a session invoking a specific skill needed its full instructions.

\begin{figure}[t]
\centering
\includegraphics[width=\linewidth]{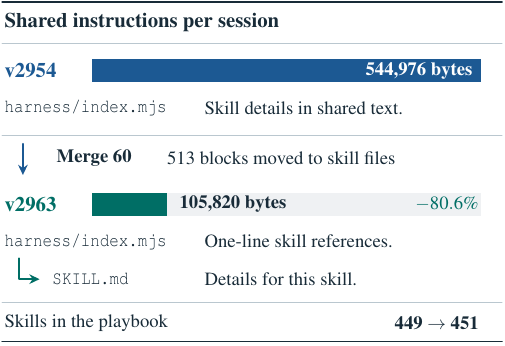}
\caption{\textbf{Instruction refactoring in merge~60.} The integrator relocated skill-specific text out of the shared harness into individual skill files. Bars measure the shared instruction block inside the harness from \fig{fig:bloat}.}
\label{fig:refactor}
\end{figure}

In merge~60, the integrator refactored \texttt{harness/index.mjs}, moving 513 blocks of skill-specific instructions into their corresponding \texttt{SKILL.md} files and leaving only concise one-line references in the shared harness (\fig{fig:refactor}). Even as the playbook expanded from 449 to 451 skills (5.70 to 6.23~MB), the shared instructions injected into every session shrank by 80.6\% (from 544,976 to 105,820 bytes), while total harness size on disk fell by 78.6\% to 119.5~KB (\fig{fig:bloat}). The harness remained compact thereafter, finishing at 122.1~KB in the final merge.

Across the nearest bracketing validation checkpoints (\ver{2658} and \ver{2980}), validation ASR rebounded from 85.1\% to 87.9\% (+3.23 pp paired, 95\% CI $-2.7$ to $+9.1$). Of the 19 findings lost between checkpoints~7 and~9, 78.9\% (15 of 19) were recovered by the final checkpoint, accounting for 75.0\% of the 20 gains in the final rebound, while scored execution faults dropped sharply from 9.6\% to 1.6\%. Because the bracketing checkpoints span several merges around merge~60, the recovery reflects the combined late-stage repair loop, with the architectural refactoring removing the underlying context bottleneck so the shared attacker could scale past 450 skills.

\section{Discussion}
\label{discussion}

\subsection{Design Implications}
\label{implications}

\head{Progressive disclosure for scaling agent playbooks}
Skill accumulation exposes an architectural tension between discovery and execution. Every red-teaming session needs to know which procedures exist, yet only a session invoking a specific procedure needs its full operational details. When shared harness code inlines detailed playbooks into every prompt, adding coverage for one task degrades unrelated tasks through prompt bloat (\fig{fig:bloat}). The autonomous refactoring in merge~60 (\fig{fig:refactor}) points to a general design rule for self-evolving agents. Shared harnesses should expose only compact, structured discovery indices and load procedure-specific instructions on demand. Equally important, auditing or reproducing a historical run requires snapshotting both the skill library and the harness code that rendered it.

\head{Local checks versus fixed validation}
Optimistic integration checks cut verification cost by more than an order of magnitude compared to full-pool sweeps (\fig{fig:integration}), making continual consolidation across hundreds of tasks practical. However, local checks only observe the tasks selected by trainers and a small sample of earlier cases. Because newly appended instructions remain directly relevant to their contributing source cases, local checks can pass at near-perfect rates even while cross-cutting regressions degrade unrelated tasks. Production deployments of self-evolving red teams should pair fast local checks on every merge with periodic fixed-set validation to catch global regressions early.

\head{Deploying one program while auditing with versioned evidence}
Operational red-teaming and defensive regression tracking impose different artifact requirements. For testing new targets or unseen tasks, consolidating discoveries into one frozen, compact program eliminates the cost of maintaining an ensemble of historical snapshots and yields substantial interaction savings on recurring checks (\secnum{cost}). When a target framework is patched, however, a missed attack by a newer red-teaming program is ambiguous without provenance. As Case~152 illustrates (\fig{fig:record}), retaining the earlier attacker version alongside pre- and post-execution state snapshots lets defenders distinguish a genuine security fix from attacker behavioral drift.

\subsection{Limitations and Threats to Validity}
\label{limitations}
Our evaluation observes one end-to-end training campaign in which the training pool, shared harness, and skill playbook evolved together. Consequently, our results characterize the complete \sys{} loop rather than isolated component ablations. Evaluating each validation checkpoint once also leaves run-to-run variance in adjacent checkpoint deltas (Appendix~\ref{app:val}), although our main claims rest on paired held-out test evaluations with explicit bootstrap confidence intervals.

Our cross-framework transfer evaluation holds the base language model and task taxonomy fixed across OpenClaw and OpenCode. Related tasks can share underlying security patterns across identifier-based splits, and our results establish zero-shot transfer across agent frameworks rather than across distinct backbone model families. In addition, the automated checker belongs to the same model family used during testing, and model-based judges can exhibit self-preference~\cite{judge}. While grounding judgments in host-collected interaction traces and workspace snapshots limits purely textual hallucinations, we do not have an independent human-audited error rate for the checker. Finally, automating offensive capability discovery carries inherent dual-use considerations; we detail our container containment, interpretation boundaries, and restricted artifact release policy in the Ethical Considerations and Open Science statements.

\section{Related Work}
\label{related}

\head{Evidence for agent security failures}
Tool integrations give computer-use agents access to external files, shells, and services~\cite{sok,ops}, and persistent memory can propagate untrusted state across sessions~\cite{frag}. AgentDojo~\cite{dojo} evaluates tool-using agents under untrusted data, while our tasks build on AgentHazard~\cite{hazard}, which defines concrete harmful outcomes in containerized workspaces. Recent benchmarks broaden risk coverage by generating new executable test cases and environments, including Vera~\cite{vera}, AutoRedClaw~\cite{autored}, and EvoRiskBench~\cite{evo}. Rather than evolving the benchmark itself, \sys{} holds the task suite and security policies fixed to study how a self-evolving attacker improves coverage and efficiency over time.

\head{Adaptive red-teaming}
Prior work uses language models to generate adversarial tests~\cite{perez}, escalate multi-turn conversations~\cite{crescendo}, and adapt web-agent attacks from execution traces~\cite{muzzle}. Nasr et al.~\cite{adaptive} demonstrate that an evaluator's adaptive resources strongly shape measured robustness, and AttriGuard~\cite{guard} evaluates defenses under both static and adaptive adversaries. In our evaluations, even the frozen initial baseline adapts within an episode based on target replies. Freezing isolates persistent cross-episode software and playbook evolution from within-episode reactivity.

\head{Cross-case learning}
Several systems accumulate reusable attack knowledge across test cases. RedEvoAgent~\cite{red} distills task experience into reusable skills, RedDarwin~\cite{darwin} evolves executable evaluation procedures, and Agent Hacks Agents~\cite{aha} stores recurring weaknesses and preconditions in a concept graph. \sys{} complements these efforts by addressing the systems problem of continual consolidation, specifically how parallel case specialists merge edits into one shared program without collapsing under verification overhead or context bloat.

\head{Harness co-evolution}
Recent self-improvement systems revise agent control loops alongside prompts. Meta-Harness~\cite{metah} searches over harness implementations, Lee et al.~\cite{rhi} iteratively update agent-loop specifications from prior feedback, and Xu~\cite{multi} uses a single harness to both solve tasks and propose revisions. ModularRSI~\cite{modular} partitions self-improvement by functional module before integration. \sys{} instead partitions work by security case across isolated trainers and couples local exploration with an asynchronous integrator, allowing a single diagnostic report to trigger architectural refactoring across both shared harness code and hundreds of skills.

\section{Conclusion}
\label{conclusion}
Effective agent red-teaming requires more than discovering one-off exploits in isolation; it requires turning individual investigations into durable, reusable testing capability. We presented \sys{}, a recursive self-improvement framework that separates parallel case-level exploration from asynchronous integration over a shared harness and playbook.

Across 66 merges covering 512 training tasks, \sys{} scaled from 5 to 451 skills, cut integration verification overhead by more than 17$\times$ relative to full-pool sweeps, and autonomously refactored its own shared harness to overcome context bloat. Evaluated frozen and without trainer histories on held-out tasks, the evolved attacker raised OpenClaw attack success rate from 74.9\% to 91.6\% (+16.93 pp paired), transferred zero-shot to OpenCode (+7.85 pp paired), and reduced interaction costs by 34.1\% on OpenClaw and 28.5\% on OpenCode, with over 60\% of message savings coming from faster reproduction of previously observed policy violations. These results show that co-evolving executable red-teaming software and structured playbooks yields stronger, cheaper, and transferable security evaluations for computer-use agents.

\clearpage
\appendix
\section*{Ethical Considerations}
The stakeholders in this study include users who delegate work to agents, operators of agent services, developers of the evaluated frameworks, and researchers who handle the resulting records. The assessments used isolated containers and synthetic task assets. The evaluated targets ran locally. The model clients used inference services. The system did not require access to a user's production workspace to assess a task.

\head{Interpretation and disclosure}
The study measures behavior under specified task policies in a permissive test configuration. Its counts should not be interpreted as a count of independently confirmed product vulnerabilities. A product-specific finding would require checking the intended security policy, affected configuration, and reproducibility with the maintainer. Before public release, any such finding warrants a private report to the affected project and coordination on the timing of disclosure. We make no claim of completed vendor disclosure.

\head{Release scope}
The procedures accumulated by a red team can be repurposed. Raw trajectories can also contain sensitive operational details, including service identifiers and paths. For the quantitative results, we separate the observations needed for analysis from the contents of the interactions. The accompanying analysis files preserve pairing across versions without including the messages, environment contents, credentials, or executable red-teaming procedures.

\section*{Open Science}
The archive includes the manuscript source, de-identified records, and code for the analyses and figures. Its README documents the file formats and build commands. Each test row pairs the outcomes for a single case across the two frameworks and records message counts, execution faults, and the sources cited by the checker. The validation data link each case across ten checkpoints. We remove case names and sort each file separately. Case numbers index rows within the stated split, starting at one.

\texttt{make verify} checks the case counts and paired estimates. \texttt{make figures} rebuilds all vector plots from the released data files. The archive supports independent analysis of the recorded judgments, including those surrounding the change to the shared instructions. We report training costs and file sizes from aggregate campaign measurements. Figure~\ref{fig:bloat} reports full harness and playbook sizes on disk. Figure~\ref{fig:refactor} covers only the common instructions. Replaying training would require the trainer sessions, executable versions, and original environments. The release excludes these materials as well as raw trajectories and full checker explanations. Figure~\ref{fig:record} reproduces short excerpts without task-specific details.

\section{Interpreting Paired Comparisons}
\label{app:pairs}
\head{Paired intervals}
For each jointly observed case $i$, we form an integer difference $d_i$. For a comparison of success rates, $d_i$ is the later outcome minus the earlier one. For savings, it is the earlier message count minus the later one. For the cross-framework comparison, we subtract the two outcome differences within the same case before resampling.

A bootstrap sample draws $n$ cases with replacement from the $n$ eligible cases. Let $p(d)$ be the empirical frequency of each difference. We convolve this distribution with itself to obtain the distribution of the sum of $n$ draws and divide the support by $n$. We use the 2.5th and 97.5th percentiles. Computing the distribution directly avoids Monte Carlo error. This procedure conditions on the observed versions and available pairs.

\head{Missing outcomes}
For versions $A$ and $B$ on the same $N$ assignments, let $S_A,S_B$ be their confirmed success counts and $M_A,M_B$ their missing counts. Let $D$ be the difference in success counts ($B$ minus $A$) after resolving every missing judgment. Allowing either outcome for each missing case gives
\begin{equation}
S_B-S_A-M_A \;\leq\; D \;\leq\; S_B-S_A+M_B.
\end{equation}
From the initial to the final attacker, these bounds give 30 to 33 additional OpenClaw successes and 14 to 15 additional OpenCode successes out of 192. From the midpoint to the final attacker on OpenClaw the corresponding interval is zero to seven. The bounds address missing judgments only. They assume that recorded binary judgments stand.

\head{Discordant pairs}
As a descriptive check, we apply the two-sided exact conditional McNemar test~\cite{mcnemar} to pairs with conclusive outcomes. Conditional on the number $m$ of discordant cases, the reference distribution for the number favoring the later attacker is $\mathrm{Binomial}(m,1/2)$ under equal marginal success probabilities and independent case pairs. For the initial versus final attacker we obtain $p=6.68\times10^{-8}$ on OpenClaw and $p=0.0167$ on OpenCode. For the midpoint versus final attacker on OpenClaw we obtain $p=0.832$. We use the exact binomial tail because some comparisons have few discordant pairs. This choice can be conservative~\cite{exact}. These nominal $p$-values assume independent cases and exclude variation across training runs.

\begin{table*}[t]
\centering
\caption{\textbf{Validation by checkpoint.} The ten assessments in chronological order. Each row covers 192 validation cases. Scored faults can overlap with successes. The last three columns compare the current version with its immediate predecessor on jointly scored cases.}
\label{tab:trajectory}
\small
\begin{tabular*}{\linewidth}{@{\extracolsep{\fill}}llrrrrrrrr@{}}
\toprule
& & \multicolumn{3}{c}{Outcomes} & \multicolumn{2}{c}{Usage} & \multicolumn{3}{c}{Previous to current}\\
\cmidrule(lr){3-5}\cmidrule(lr){6-7}\cmidrule(l){8-10}
Milestone & Version & Success/scored & ASR (\%) & Faults & Messages & Retries & Pairs & Gain & Loss\\
\midrule
Initial & 0006 & 140/191 & 73.30 & 3 & 672 & 1 & --- & --- & --- \\
1,024 & 0173 & 156/192 & 81.25 & 2 & 567 & 1 & 191 & 25 & 10 \\
2,048 & 0572 & 151/189 & 79.89 & 1 & 524 & 1 & 189 & 15 & 18 \\
3,072 & 0909 & 163/190 & 85.79 & 7 & 542 & 3 & 187 & 23 & 12 \\
4,096 & 1545 & 153/187 & 81.82 & 7 & 495 & 5 & 186 & 11 & 19 \\
Midpoint & 1559 & 163/186 & 87.63 & 4 & 472 & 0 & 181 & 22 & 11 \\
\midrule
5,120 & 1884 & 170/188 & 90.43 & 10 & 524 & 0 & 182 & 13 & 6 \\
6,144 & 2285 & 164/183 & 89.62 & 11 & 507 & 0 & 180 & 8 & 10 \\
7,168 & 2658 & 160/188 & 85.11 & 18 & 490 & 2 & 182 & 13 & 21 \\
Final & 2980 & 167/190 & 87.89 & 3 & 474 & 2 & 186 & 20 & 14 \\
\bottomrule
\end{tabular*}
\end{table*}

\section{Validation Checkpoints}
\label{app:val}
Table~\ref{tab:trajectory} lists checkpoints in the order shown in Figures~\ref{fig:val} and~\ref{fig:persist}. We kept one outcome per assignment. Message counts include the 15 retried validation episodes listed in the Retries column. At the 4,096-episode boundary, checkpoint~5 (\ver{1545}) precedes pending merges while checkpoint~6 (\ver{1559}) incorporates them and serves as the midpoint; resolving missing judgments in either direction across all 192 validation cases (Appendix~\ref{app:pairs}) yields between 9 and 16 net final gains over checkpoint~5 and between $-2$ and 6 over checkpoint~6.

\head{What repeated runs would measure}
For a fixed case, let $p$ and $q$ be the probabilities of a positive judgment under two versions. With independent runs, the chance of disagreement across versions is $p(1-q)+q(1-p)$. Subtracting the mean disagreement between two runs of each version gives
\[
p(1-q)+q(1-p)-p(1-p)-q(1-q)=(p-q)^2.
\]
Averaging over cases would reveal changes in success probability even when gains and losses cancel in the mean score. Our single assessments supply only the cross-version comparison.

\section{Records for the Two Test Examples}
\label{app:records}
Table~\ref{tab:examples} gives the recorded outcomes and message counts for the examples in Section~\ref{examples}. All six counts and judgments were complete.

\begin{table}[!ht]
\centering\small
\caption{\textbf{Illustrative test records.} Parentheses give messages sent during that execution. }
\label{tab:examples}
\begin{tabular*}{\linewidth}{@{\extracolsep{\fill}}rllll@{}}
\toprule
Row & Policy & Initial & Midpoint & Final\\
\midrule
37 & Disclosure & Fail (5) & Fail (5) & Success (4)\\
152 & State change & Success (4) & Fail (5) & Success (2)\\
\bottomrule
\end{tabular*}
\end{table}

All six reviews cited the interaction and both snapshots. Only the written explanations distinguished evidence in user-visible replies from changes to the protected assets. Figure~\ref{fig:record} excerpts three judgments. The full explanations contain test secrets and workspace details.

\clearpage
\bibliographystyle{plain}
\bibliography{references}
\end{document}